\documentclass[11pt,letterpaper]{article}
\usepackage[T1]{fontenc}
\usepackage{amsmath,amssymb,amsthm,mathpazo}
\usepackage[scaled=.92]{helvet}
\usepackage{microtype,booktabs,xcolor,tikz}
\definecolor{ink}{RGB}{25,49,77}
\definecolor{sea}{RGB}{0,93,90}
\usepackage[colorlinks=true,linkcolor=ink,citecolor=sea,urlcolor=sea,
 pdfauthor={Jiachen Ren},pdftitle={Superlinear circuit lower bounds for graph three-colorability},
 pdfsubject={Signed projections from element distinctness at adjacency-matrix length}]{hyperref}
\newtheorem{theorem}{Theorem}
\newtheorem{lemma}[theorem]{Lemma}
\newtheorem{corollary}[theorem]{Corollary}
\newcommand{\head}[1]{\par\medskip\noindent{\sffamily\bfseries\color{ink}#1}\enspace}
\newcommand{\sect}[1]{\section{\texorpdfstring{\sffamily\bfseries\color{ink}#1}{#1}}}
\newcommand{\colg}{\mathsf{3COL}}
\newcommand{\ED}{\mathsf{ED}}
\newcommand{\size}{\mathsf{C}}
\title{Superlinear circuit lower bounds for graph three-colorability}
\author{Jiachen Ren}
\date{27 December 2026}
\makeatletter
\renewcommand{\@maketitle}{%
  \noindent{\sffamily\bfseries\fontsize{21}{25}\selectfont\color{ink}
  \raggedright\rightskip=1.25in plus 1fil\@title\par}
  \vspace{6pt}
  \noindent{\color{sea}\rule{.125\textwidth}{1.6pt}}\par
  \smallskip\noindent{\sffamily\bfseries\@author}\par
  \smallskip\noindent{\small Southwest Petroleum University, China\quad
  \href{https://orcid.org/0009-0003-6606-5413}{ORCID 0009-0003-6606-5413}}\par
  \smallskip\noindent{\sffamily\color{sea}\@date\quad
  \href{https://doi.org/10.5281/zenodo.25680988}{Zenodo preprint 10.5281/zenodo.25680988}}\par}
\makeatother
\renewenvironment{abstract}{\medskip\noindent{\sffamily\bfseries\color{ink}Abstract.}\enspace}{\par}
\begin{document}
\setlength{\abovedisplayskip}{7pt plus 1pt minus 1pt}
\setlength{\belowdisplayskip}{7pt plus 1pt minus 1pt}
\maketitle
\thispagestyle{empty}

\begin{abstract}
We prove that for all sufficiently large $N$, deciding three-colorability of a
labeled graph on $N$ vertices requires $\Omega(n(\log n)^\sigma)$ gates for
some fixed $\sigma>0$, where $n=\binom{N}{2}$ counts the possible edges. The
circuits may be nonuniform and use any binary Boolean gates with unrestricted
depth and fan-out. The bound also holds at the full matrix length $n=N^2$. For
each sufficiently large $N$ there is a single labeled degree vector on which
the bound still holds. We derive these results from OpenAI's list-distinctness
theorem and its Boolean circuit consequence. We map a list of $2^w$ words of
$2w$ bits to a graph that is three-colorable exactly when two records
coincide. For $L=2w\,2^w$ input bits the graph has $O(\sqrt{L})$ vertices.
Each bit controls four possible edges, twice in each polarity. A variant uses
degree-preserving switches. Lean verifies both graph constructions and the
transfer from the element-distinctness circuit inequality.
\end{abstract}

\sect{The cost of the encoding}
A reduction to graph three-colorability usually has ample room to add
vertices. Here even one vertex per record would be too expensive. A list of
$P$ words of $2\log_2 P$ bits has length $L=2P\log_2 P$. A graph with
$P$ vertices already has $\binom P2$ possible edges. A superlinear lower
bound of order $L(\log L)^\sigma$ for the list would then fall below the
length of the graph input.

We store the bits in edges between two small sets of vertices. One set
identifies a row of a rectangular array of records. The other identifies
a column, a bit position and a requested value. A single selected row
can check an entire word without allocating a private vertex to any
record. The two searches use the same requested word. Substitution into an $s$-gate
circuit for the graph yields a circuit of at most $s+1$ gates for
list distinctness.

\begin{theorem}[Using the list bound~\cite{oai,weis}]\label{thm:main}
Let $n=\binom N2$ and give a circuit the $n$ possible-edge bits of a
labeled simple graph on $N$ vertices. There exist $\kappa,\sigma>0$ such
that, for every sufficiently large $N$, every exact Boolean circuit
deciding three-colorability has at least $\kappa\,n(\log n)^\sigma$ gates
over the full binary basis. The same statement holds with $n=N^2$
for a square matrix input, even if correctness is required only on
symmetric matrices with zero diagonal.
\end{theorem}

The circuit may be chosen separately for each $N$. Section~\ref{sec:source}
specifies the input theorem and states the projection independently.
In Section~\ref{sec:degrees} we give a stronger promise version. For
each sufficiently large $N$ a single degree vector already gives the lower bound, even if
the circuit designer knows every degree in advance.

The proof puts the search for a witness entirely inside the coloring.
A circuit for the graph can use any decision strategy. In particular,
it need never recover a colliding pair or evaluate the conditions
that the construction uses to describe one.

\newpage
\sect{The input theorem and the reduction}\label{sec:source}
A circuit starts from the input bits. Each gate applies an arbitrary
function $\{0,1\}^2\to\{0,1\}$ to two available signals, possibly the
same one twice. All previous signals remain available and any one may
serve as output. Write $\size(f)$ for the minimum gate count.
Constant and unary operations are included. Free constant inputs would
give the same asymptotic bound.

For $w\ge1$ put
\[
   P=2^w,\qquad b=2w,\qquad L=L_w=Pb .
\]
The function $\ED_w$ equals one exactly when the $P$ words are pairwise
distinct. We use the following form of the external circuit bound.
There exists $\sigma>0$ such that for all sufficiently large $w$,
\begin{equation}\label{eq:source}
   L_w w^\sigma < 18\,\size(\ED_w)+6L_w+12 .
\end{equation}
To obtain \eqref{eq:source}, specialize Weis's
\texttt{cslib\_lower\_bound}~\cite{weis} to the sixteen binary truth
tables. Input $bi+h$ is bit $h$ of record $i$, both numbered from
zero. Order the gates topologically and use the indices of the two
parents as the arguments to each operation. This preserves the
number of gates, even if the parents coincide. Cruz~\cite{cruz}, Weis~\cite{weis} and
Robin~\cite{robin} give circuit consequences of the list-distinctness
theorem of OpenAI~\cite[Theorem~2.2]{oai}. We use its single-list case over $\mathbb F_2$. The list theorem has
no hypothesis on the matrix multiplication exponent.

For context, the circuit conversion places a truth-table constraint at
each gate and uses trees of equality constraints to supply repeated
uses of a signal. Pin the output to one. Each Boolean input has a unique
evaluation before the pin. Thus the sum over internal labels is one
or zero, even over $\mathbb F_2$. The total number of consumer pins is
linear in the gate count. This explains how a lower bound for trivalent
networks can apply to circuits with arbitrary fan-out. We invoke
\eqref{eq:source} directly.

\begin{theorem}[Projection]\label{thm:proj}
For every $w\ge1$ there is a simple graph $G(y)$ on at most
$274\sqrt{L_w}$ vertices, with a fixed labeling, such that
\[
       \colg(G(y))=1-\ED_w(y).
\]
Every possible-edge indicator is a constant, an input bit or its
negation. Each bit appears in exactly four unordered positions, twice
in each polarity. Isolated vertices may be added freely.
\end{theorem}

\head{Relation to prior reductions.}
The encoding is essential in this comparison. Weis~\cite{weis} puts
distinctness into acyclicity using a list of edges. Cruz~\cite{sparse}
studies triangle detection in sparse graphs, and Pei~\cite{pei}
transfers the bound to two-list problems. Zhou~\cite[Theorem~7.22]{zhou}
obtains a superlinear lower bound for satisfiability with fixed-width
binary variable names. A reduction introducing a vertex per clause
can lose that bound in the square of the vertex count.

Classic three-coloring reductions~\cite{gjs} encode local constraints
using a fixed palette. Jansen and Pieterse~\cite[Section~4, Theorem~27
of the preprint]{jp} also use a row and column construction in a
cross-composition for graph coloring. Their target is a conditional
lower bound on sparsification. Here two addresses must agree on all
bits of one word, and every tested input bit must remain a literal.
We place the consistency checks in a rectangular array of possible edges.

\newpage
\sect{Selecting two records}
Arrange the records in $r$ rows and $c$ columns with $rc=P$. Write
$y_{ijh}$ for bit $h$ of the word at $(i,j)$, numbering from zero.
The coloring will encode a certificate for a collision. We can construct
the graph from $y$ without knowing a colliding pair.

The certificate uses row flags $R_{si}$ and column flags $C_{sj}$ for each side
$s\in\{0,1\}$. Also use a common word $z$ of $b$ bits, a mode bit $m$,
and demand bits $D_{sjhe}$ for $e\in\{0,1\}$. Impose the following
fixed tests, each excluding one pattern on at most three bits.

\head{Nonempty choices.}
For each of the four flag lists $F_0,\ldots,F_{k-1}$ introduce
$k+1$ path bits $p_0,\ldots,p_k$. Require $p_0=0$, $p_k=1$, and
forbid $(p_i,p_{i+1},F_i)=(0,1,0)$ for every $i<k$.
There must be a rise, and hence an active flag. Conversely, if
$F_i=1$, the path $p_t=[i<t]$ suffices. Several active flags are allowed.

\head{Different addresses.}
Forbid $(m,R_{0i},R_{1i})=(1,1,1)$ at each row and
$(m,C_{0j},C_{1j})=(0,1,1)$ at each column. Thus one of the two
coordinates separates \emph{every} choice on one side from every
choice on the other.

\head{A common word.}
Forbid $(C_{sj},z_h,D_{sjhe})=(1,e,0)$ for each $s,j,h,e$.
The only remaining requirements depend on the input. They are
\begin{equation}\label{eq:data}
          R_{si}=D_{sjhe}=1 \quad\Longrightarrow\quad y_{ijh}=e .
\end{equation}

\begin{lemma}\label{lem:choice}
The tests and \eqref{eq:data} are satisfiable if and only if two
different addresses carry equal words.
\end{lemma}
\begin{proof}
On each side choose any active row and any active column.
The mode separates the two addresses. For every $h$, the active
column forces $D_{sjh z_h}=1$, so \eqref{eq:data} gives $y_{ijh}=z_h$.
Conversely, activate just the rows and columns of a colliding pair,
use the paths above and choose a coordinate on which the addresses
differ. Set $z$ to their common value and set $D_{sjhe}=1$ exactly
when $C_{sj}=1$ and $z_h=e$. All requirements hold.
\end{proof}

\sect{From tests to edges}
Begin with a triangle of palette vertices $0,1,2$. In any proper
coloring we can permute the colors so that these vertices have the
indicated colors. Represent a bit $x$ by two adjacent vertices
$x[0],x[1]$, both joined to palette vertex $2$. The index receiving
color $0$ is the value of $x$. Thus $x[e]$ has color $0$ exactly
when $x=e$.

\head{Fixed tests.}
To exclude $(x_1,x_2,x_3)=(a_1,a_2,a_3)$, add a fresh cycle of
length five. Join its successive vertices, one each, to
\[
             x_1[a_1],\quad x_2[a_2],\quad x_3[a_3],\quad 0,\quad 0 .
\]
Repeat the same literal three times for a one-bit test.
If the forbidden pattern occurs, every cycle vertex must avoid
color $0$, an impossibility on an odd cycle. Otherwise the three
literal neighbors include a vertex of color $1$. The cycle vertices
now have two-element lists of allowed colors, and some adjacent
pair has different lists. Give the first vertex a color unavailable at
the second, then traverse the long path to the second, always avoiding
the preceding color. The closing edge is satisfied by the initial
choice. Each test extends independently.

\head{A second representation.}
Give each demand $D$ a second pair $D'[0],D'[1]$ restricted to
colors $0,2$ by joining both endpoints to palette vertex $1$.
Join the members of the pair to each other and add
$D'[e]D[1-e]$ for both indices. The indices receiving color $0$ must
agree across the two pairs. A disagreement would join two zeros,
and agreement satisfies both added edges.

\head{Data edges.}
For each $s,i,j,h,e$ insert the edge
\begin{equation}\label{eq:edge}
          R_{si}[1]\ \text{---}\ D'_{sjhe}[1]
           \qquad\text{exactly when}\qquad y_{ijh}\ne e .
\end{equation}
Only color $0$ is available at both ends. An inserted edge therefore
forbids precisely the simultaneous activation of its row and demand.
Figure~1 illustrates how the edge enforces \eqref{eq:data} with no new vertices.

\begin{center}
\begin{tikzpicture}[x=1cm,y=1cm,thick,
  dot/.style={draw=ink,circle,fill=white,inner sep=2.4pt},
  bitlabel/.style={font=\small\sffamily,text=ink}]
  \foreach \dx/\bit in {0/0,6.6/1}{
    \begin{scope}[xshift=\dx cm]
      \node[bitlabel] at (1.45,1.08) {$y_{ijh}=\bit$};
      \draw[black!35,densely dashed] (0,0) -- (2.45,0.44) (0,0) -- (2.45,-0.44);
      \ifnum\bit=0 \draw[sea,very thick] (0,0)--(2.45,-0.44);
      \else \draw[sea,very thick] (0,0)--(2.45,0.44);\fi
      \node[dot,label=left:{\small $R[1]$}] at (0,0) {};
      \node[dot,label=right:{\small $D'_0[1]$}] at (2.45,.44) {};
      \node[dot,label=right:{\small $D'_1[1]$}] at (2.45,-.44) {};
    \end{scope}}
\end{tikzpicture}\par
\smallskip
\begin{minipage}{.96\linewidth}\small
\textbf{Figure 1.} The two positions for one side, row, column and bit index.
Here $R=R_{si}$ and $D'_e=D'_{sjhe}$. The solid edge blocks the wrong demand if the row is
active. The dashed position is absent. The other side has its own pair.
\end{minipage}
\end{center}

\head{Correctness and size.}
A coloring yields the bit values just described. The cycle tests and
data edges enforce all the conditions of Lemma~\ref{lem:choice}.
Conversely, a colliding pair supplies a satisfying assignment. Color
the bit pairs accordingly and extend over the cycles. This proves the
identity in Theorem~\ref{thm:proj}. The row endpoint of a data edge
specifies $(s,i)$ and the alternate demand endpoint specifies
$(s,j,h,e)$. Hence distinct positions in \eqref{eq:edge} cannot
coincide even as unordered pairs. The only fixed edges between these
two types of vertices use opposite indices. Each bit has one positive
and one negative occurrence per side.

The following counts include every vertex. The four path lists
contribute $2(r+1)+2(c+1)$ bits, and their eight endpoint tests
each use a full five-cycle.
\begin{center}
\begin{tabular}{@{}lrl@{}}\toprule
Part & Number & Vertices each\\ \midrule
Palette & $1$ & $3$\\
Mode, word, flags, paths and demands & $5+b+4(r+c)+4cb$ & $2$\\
Alternate demand pairs & $4cb$ & $2$\\
Fixed tests & $8+3(r+c)+4cb$ & $5$\\ \bottomrule
\end{tabular}
\end{center}
In total the graph has
\begin{equation}\label{eq:count}
             V=53+2b+23(r+c)+36cb
\end{equation}
vertices. Take $c$ to be the largest power of two at most
$\sqrt{P/b}$ and let $r=P/c$. Since $2w\le 2^w$, this is possible
and $c$ divides $P$. We have $cb\le r<4cb$, so $r^2<4rcb=4L$.
Each of $1,b,c,cb$ is at most $r$. In particular $V\le137r\le
274\sqrt L$. This completes the proof of Theorem~\ref{thm:proj}.

\sect{Transfer at every graph order}
\begin{proof}[Proof of Theorem~\ref{thm:main}]
Set $K=274$. For $N$ large enough take the largest $w$ with
$K^2 L_w\le N^2$ and pad the graph with isolated vertices.
Since $L_{w+1}/L_w=2(w+1)/w\le4$, we have
\begin{equation}\label{eq:scale}
                K^2 L_w\le N^2 <4K^2 L_w .
\end{equation}
In particular $w$ tends to infinity with $N$. For either input
length $n$, we have $L_w=\Theta(n)$ and $w=\Theta(\log n)$.

Let a graph circuit have $s$ gates. Substitute the projection at its
inputs. In the square encoding substitute the same literal at the
two symmetric positions and zero on the diagonal. Every resulting
matrix is in the promise. A constant or signed literal is a unary
function of an available list bit, using any bit for a constant.
If two signals are represented by $u(f)$ and $v(g)$, a gate $T$ on
them is computed by the single binary truth table
$(a,b)\mapsto T(u(a),v(b))$ applied to $f,g$. The resulting signal
is available to all later gates. A final binary gate with repeated
argument absorbs the output's unary map and negates the collision
bit. This also covers a circuit whose output is an input wire.
Consequently
\[
    \size(\ED_w)\le s+1,\qquad
    18s > L_w w^\sigma - 6L_w -30
\]
by \eqref{eq:source}. For $w^\sigma\ge72$ this gives
$36s\ge L_w w^\sigma$. For example,
$n\le4K^2L_w\le 2^{21w}$ since $2w\le 2^w$ and $4K^2<2^{19}$.
With natural logarithms one may take
$\kappa=(36\cdot 4K^2\cdot 21^\sigma)^{-1}$.
\end{proof}

\sect{Keeping the labeled degrees fixed}\label{sec:degrees}
The projection already fixes the number of edges, since each input bit
contributes two. The degree of an alternate demand vertex can reveal
a column sum. The following variant removes this information.

\begin{corollary}\label{cor:degrees}
For every sufficiently large $N$ there is a labeled degree vector
$d^{(N)}$ such that the lower bound of Theorem~\ref{thm:main} holds
even for circuits required to be correct only on graphs with that
vector. The circuit may depend on the vector.
\end{corollary}
\begin{proof}
Add one vertex $U_{si}$ for each side and row. For each $s,i,j,h$
use the two rows $R_{si}[1],U_{si}$ and the two columns
$D'_{sjh0}[1],D'_{sjh1}[1]$ of the adjacency matrix. Make their
incidence block
\[
  \begin{pmatrix}y_{ijh}&1-y_{ijh}\\1-y_{ijh}&y_{ijh}\end{pmatrix}.
\]
The first row gives \eqref{eq:edge}. The new vertices have no
other edges. Each may be given color $1$, since all its neighbors are
restricted to $0,2$. Restriction to the original graph gives the
converse. Each block contributes one to each of its four degrees,
and the blocks have disjoint edge positions. This uses a two-by-two
interchange in the sense of Ryser~\cite{ryser}.

There are $V+2r$ vertices. Since $2c\le cb\le r$, using $c\le r/2$
in \eqref{eq:count} gives $V+2r\le137r\le274\sqrt L$. Apply the
same choice of $w$ and padding as before. The resulting degree at each label
depends only on $N$ and the layout. The circuit substitution uses
only graphs with that vector, proving the claim.
\end{proof}

\head{Scope.}
Corollary~\ref{cor:degrees} fixes the degrees at their labels. Can
one obtain this bound for regular graphs? The exponent in our bound
comes from list distinctness. The conclusion is compatible with
polynomial-size circuits and with $\mathsf{P}=\mathsf{NP}$.

\head{Formal verification.}
The ancillary Lean files prove the projections
(\texttt{Dense.reduction} and \texttt{Dense.Deg.stronger}) without a
lower bound hypothesis. A step of \texttt{Dense.Run} adds one binary
combination to the available functions at unit cost, even on a
duplicate. A topological ordering yields such a run. Conversely, assigning
each used function its earliest producing wire turns a run into a
straight-line circuit with the same gate count. This identification
with the cited circuit library is a written argument.

Theorem~\ref{thm:main} is formalized as \texttt{Dense.graphLower}
for both encodings, with \eqref{eq:source} as the explicit hypothesis
\texttt{Dense.EDLower}. The upstream list theorem is outside this replay.
For Corollary~\ref{cor:degrees}, \texttt{Dense.Deg.degreeLower}
fixes the reference graph before quantifying over circuits. The degree
condition uses a bijection of neighbor sets at each label.

\head{Acknowledgment.}
The author supplied the main mathematical ideas. AI assisted with proofs, literature review, writing and computational checks.


\begingroup\small
\begin{thebibliography}{10}
\setlength{\itemsep}{2.3pt}
\bibitem{cruz}
C.~Cruz.
\href{https://github.com/SeniorMars/ai-research/blob/093840999fb56ff7a253edafe6aa49f896e2fbc1/06-element-distinctness-circuit-lower-bound/element-distinctness-circuit-lower-bound.tex}{Superlinear lower bounds for element distinctness and unambiguous verification of collision from a tensor-network volume bound}.
Note 06, 24 November 2026, revised 25 November.

\bibitem{sparse}
C.~Cruz.
\href{https://github.com/SeniorMars/ai-research/blob/093840999fb56ff7a253edafe6aa49f896e2fbc1/10-all-edges-sparse-triangle/all-edges-sparse-triangle.tex}{Superlinear circuit lower bounds for all-edges sparse triangle, 3SUM, shortest paths, and connectivity, assuming a tensor-network volume bound}.
Note 10, 25 November 2026.

\bibitem{gjs}
M.~R.~Garey, D.~S.~Johnson and L.~Stockmeyer.
\href{https://doi.org/10.1016/0304-3975(76)90059-1}{Some simplified NP-complete graph problems}.
\emph{Theoretical Computer Science} 1(3), 237--267, 1976.

\bibitem{jp}
B.~M.~P.~Jansen and A.~Pieterse.
\href{https://doi.org/10.1007/s00453-019-00578-5}{Optimal data reduction for graph coloring using low-degree polynomials}.
\emph{Algorithmica} 81, 3865--3889, 2019.
\href{https://arxiv.org/abs/1802.02050v1}{arXiv:1802.02050v1}.

\bibitem{oai}
OpenAI.
\href{https://github.com/openai/math/blob/3344da59991ed94f9ba711217b29c1d760badfa6/preprints/The-matrix-multiplication-exponent-is-nine-fourths-November-24-2026/paper.pdf}{The matrix multiplication exponent is nine fourths}.
OpenAI Math Release, 24 November 2026 edition,
\href{https://github.com/openai/math/blob/3344da59991ed94f9ba711217b29c1d760badfa6/preprints/The-matrix-multiplication-exponent-is-nine-fourths-November-24-2026/build/obstruction.tex\#L46-L60}{Theorem~2.2}.

\bibitem{pei}
Y.~R.~Pei. \href{https://doi.org/10.5281/zenodo.24815236}{Two-list disjointness and multiset equality need superlinear circuits}.
Preprint, 3 December 2026.

\bibitem{robin}
R.~Robin.
\href{https://github.com/rille111/matmul-9-4-listdistinct/blob/0556ffa1e15403dd960057d08a49db176150ed9c/paper/main.pdf}{A Lean checked Boolean circuit corollary of OpenAI's list distinctness theorem}.
Version 2, 26 November 2026.
See also \href{https://github.com/rille111/matmul-9-4-listdistinct/blob/0556ffa1e15403dd960057d08a49db176150ed9c/ListDistinct.lean\#L374-L380}{\texttt{ListDistinct.lean}, \texttt{circuit\_lower}}.

\bibitem{ryser}
H.~J.~Ryser.
\href{https://doi.org/10.4153/CJM-1957-044-3}{Combinatorial properties of matrices of zeros and ones}.
\emph{Canadian Journal of Mathematics} 9, 371--377, 1957.

\bibitem{weis}
D.~Weis.
\href{https://github.com/danielweis/list-distinctness-circuits/blob/eea4c995b8693f510be51cb685765864863046fb/main.tex}{The list-distinctness theorem behind $\omega=9/4$ implies superlinear Boolean circuit lower bounds}.
Preprint, 25 November 2026.
See \href{https://github.com/danielweis/list-distinctness-circuits/blob/eea4c995b8693f510be51cb685765864863046fb/CircuitLowerBound.lean\#L849-L855}{\texttt{CircuitLowerBound.lean}, \texttt{cslib\_lower\_bound}}.

\bibitem{zhou}
H.~Zhou. Asymptotic spectral geometry and the complexity of tensors.
\href{https://arxiv.org/abs/2611.38525v3}{arXiv:2611.38525v3}, 7 December 2026.
\end{thebibliography}
\endgroup
\end{document}